\pdfoutput=1
\documentclass[10pt,conference]{IEEEtran}
\IEEEoverridecommandlockouts

\usepackage{amsmath,amssymb}
\usepackage{graphicx}
\usepackage{tikz}
\usetikzlibrary{arrows.meta,calc,decorations.pathreplacing}
\usepackage[colorlinks=true,allcolors=blue!60!black]{hyperref}
\hypersetup{
  pdftitle={Radio Pulsar Navigation Systems: System Architecture and Design Considerations},
  pdfauthor={Raj Thilak Rajan, Jasmina Lazendic-Galloway, Richard Heusdens, Mark J. Bentum}
}

\begin{document}

\title{Radio Pulsar Navigation Systems:\\ System Architecture and Design Considerations%
\thanks{Accepted for publication in the 2027 IEEE Aerospace Conference. \copyright~2027 IEEE. Personal use of this material is permitted. Permission from IEEE must be obtained for all other uses, in any current or future media, including reprinting/republishing this material for advertising or promotional purposes, creating new collective works, for resale or redistribution to servers or lists, or reuse of any copyrighted component of this work in other works.}}

\author{
\IEEEauthorblockN{Raj Thilak Rajan\IEEEauthorrefmark{1},
Jasmina Lazendic-Galloway\IEEEauthorrefmark{2},
Richard Heusdens\IEEEauthorrefmark{3} and
Mark J. Bentum\IEEEauthorrefmark{2}}
\IEEEauthorblockA{\IEEEauthorrefmark{1}Delft University of Technology, 2628 CD Delft, The Netherlands}
\IEEEauthorblockA{\IEEEauthorrefmark{2}Eindhoven University of Technology, 5600 MB Eindhoven, The Netherlands}
\IEEEauthorblockA{\IEEEauthorrefmark{3}Netherlands Defense Academy, The Netherlands}
\IEEEauthorblockA{R.T.Rajan@tudelft.nl, J.Lazendic.Galloway@tue.nl, R.Heusdens@mindef.nl, M.T.Bentum@tue.nl}
}

\maketitle
\thispagestyle{plain}
\pagestyle{plain}

\begin{abstract}
Accurate navigation and timing on Earth and in near-Earth space rely primarily on global navigation satellite systems (GNSS), whose signals are degraded in obstructed environments, vulnerable to jamming and spoofing, and unavailable in deep space. Pulsars, i.e., pulsating neutron stars, offer a complementary solution as natural beacons: the times of arrival (TOAs) of pulses from several pulsars with known timing models yield the position, velocity and clock offset of the receiver. Radio pulsar navigation has historically been seen as less plausible than its X-ray counterpart, due to the need for large antennas. We revisit it from a system-level perspective for terrestrial and space platforms, and argue that the radio band offers a larger pulsar population, a mature timing infrastructure, coherent signal processing and ground testability. We present a receiver architecture, from antenna to navigation filter, and relate its subsystems to the radiometer equation. In particular, we propose a pulsar-gated and whitened array processing approach, which estimates the steering vectors of bright pulsars under strong radio-frequency interference, enabling both beamforming and attitude estimation with a single array. For an example vehicle-mounted array of 8~m$^2$, the brightest pulsars yield a range error of approximately 1--2~km within one hour, which can bound inertial navigation drift along the line of sight or discipline the on-board clock, whereas a standalone solution i.e., position and clock from at least four pulsars, requires larger apertures.
\end{abstract}

\section{Introduction}

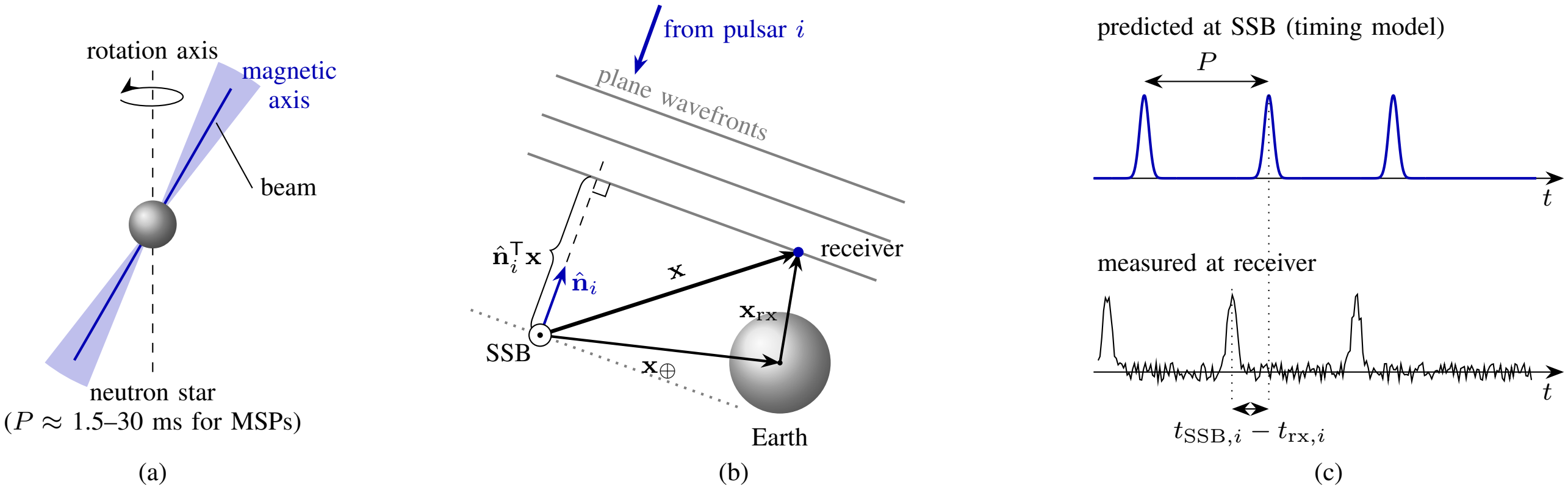
\begin{figure*}[t]
  \centering
  \begin{tikzpicture}[
  font=\footnotesize,
  >={Stealth[length=2mm]},
  accent/.style={blue!70!black},
  vec/.style={->,thick},
  wave/.style={gray,thick},
  lbl/.style={align=center,inner sep=1pt},
]
\colorlet{acc}{blue!70!black}

% ---------------------------------------------------------------------
% (a) Lighthouse model of a pulsar
% ---------------------------------------------------------------------
\begin{scope}
  \coordinate (NS) at (2,2.8);
  % beams along the magnetic axis (tilted by 30 deg)
  \fill[acc!25] (NS) -- ($(NS)+(52:1.9)$) arc[start angle=52,end angle=68,radius=1.9] -- cycle;
  \fill[acc!25] (NS) -- ($(NS)+(232:1.9)$) arc[start angle=232,end angle=248,radius=1.9] -- cycle;
  % rotation axis
  \draw[dashed] ($(NS)+(0,-1.6)$) -- ($(NS)+(0,1.75)$) node[above,lbl] {rotation axis};
  \draw[->] ($(NS)+(-0.35,1.35)$) arc[start angle=200,end angle=520,x radius=0.35,y radius=0.1];
  % magnetic axis
  \draw[acc,thick] ($(NS)+(240:1.7)$) -- ($(NS)+(60:1.7)$);
  \node[lbl,acc,anchor=west] at ($(NS)+(60:1.75)+(0.05,0)$) {magnetic\\axis};
  \node[lbl,anchor=west] at ($(NS)+(20:1.2)$) {beam};
  \draw[thin] ($(NS)+(20:1.15)$) -- ($(NS)+(58:1.3)$);
  % neutron star
  \shade[ball color=gray!60] (NS) circle (0.26);
  \node[lbl,anchor=north] at ($(NS)+(0,-1.7)$) {neutron star\\($P\approx$ 1.5--30~ms for MSPs)};
  \node at (2,0.1) {(a)};
\end{scope}

% ---------------------------------------------------------------------
% (b) Geometry: plane wavefronts, SSB, Earth and receivers
% ---------------------------------------------------------------------
\begin{scope}
  \coordinate (SSB)  at (6.2,1.6);
  \coordinate (E)    at (8.8,1.3);    % geocentre
  \coordinate (RX)   at (9.0,2.5);    % receiver
  \coordinate (F)    at (6.817,3.295);% foot of RX on the n-line
  \def\nx{0.342}\def\ny{0.940}        % unit vector n_i (70 deg)
  \def\dx{0.940}\def\dy{-0.342}       % wavefront direction

  % wavefronts through SSB and through the receiver
  \draw[wave,dotted] ($(SSB)-0.8*(\dx,\dy)$) -- ($(SSB)+2.3*(\dx,\dy)$);
  \draw[wave]        ($(F)-0.8*(\dx,\dy)$)   -- ($(RX)+0.9*(\dx,\dy)$);
  \draw[wave]        ($(F)+0.45*(\nx,\ny)-0.8*(\dx,\dy)$) -- ($(RX)+0.45*(\nx,\ny)+0.9*(\dx,\dy)$);
  \draw[wave]        ($(F)+0.9*(\nx,\ny)-0.8*(\dx,\dy)$)  -- ($(RX)+0.9*(\nx,\ny)+0.9*(\dx,\dy)$);
  \node[lbl,gray,anchor=south,rotate=-20] at ($(F)+0.9*(\nx,\ny)+0.6*(\dx,\dy)$) {plane wavefronts};

  % incoming pulses from pulsar i
  \draw[->,very thick,acc] ($(F)+2.0*(\nx,\ny)$) -- ($(F)+1.2*(\nx,\ny)$);
  \node[lbl,acc,anchor=west] at ($(F)+1.7*(\nx,\ny)+(0.1,0)$) {from pulsar $i$};

  % n_i and projection
  \draw[dashed] (SSB) -- ($(SSB)+2.05*(\nx,\ny)$);
  \draw[vec,acc] (SSB) -- ($(SSB)+0.8*(\nx,\ny)$) node[pos=0.75,right,acc] {$\hat{\mathbf{n}}_i$};
  \draw ($(F)+0.15*(\dx,\dy)$) -- ++(-0.15*\nx,-0.15*\ny) -- ++(-0.15*\dx,-0.15*\dy);
  \draw[decorate,decoration={brace,amplitude=4pt,mirror,raise=2pt}] (F) -- (SSB)
                node[midway,left=7pt,lbl] {$\hat{\mathbf{n}}_i^{\mathsf T}\mathbf{x}$};

  % Earth and receivers
  \shade[ball color=gray!25] (E) circle (0.55);
  \node at ($(E)+(0,-0.8)$) {Earth};
  % position vectors
    \draw[vec] (SSB) -- (E) node[midway,below] {$\mathbf{x}_{\oplus}$};
  \draw[vec] (E) -- (RX) node[pos=0.45,left=-1pt] {$\mathbf{x}_{\mathrm{rx}}$};
  \draw[vec,very thick] (SSB) -- (RX) node[pos=0.55,above,sloped] {$\mathbf{x}$};
  \fill (E) circle (0.8pt);

  % SSB symbol
  \draw[fill=white] (SSB) circle (0.12); \fill (SSB) circle (0.03);
  \node[below left=-1pt] at (SSB) {SSB};

  % receiver (generic)
  \fill[acc] (RX) circle (1.6pt);
  \node[anchor=west] at ($(RX)+(0.12,0.05)$) {receiver};

  \node at (8.3,0.1) {(b)};
\end{scope}

% ---------------------------------------------------------------------
% (c) Predicted and measured pulse trains
% ---------------------------------------------------------------------
\begin{scope}
  \def\xa{12.2}\def\xb{17.3}
  \def\per{1.35}\def\tdel{0.4}\def\pw{0.07}
  % top: predicted at SSB
  \draw[->] (\xa,3.3) -- (\xb,3.3) node[below left] {$t$};
  \node[anchor=south west,lbl] at (\xa,4.75) {predicted at SSB (timing model)};
  \foreach \k in {0,1,2}{
    \pgfmathsetmacro{\cc}{12.75+\k*\per}
    \draw[thick,acc,domain=\cc-0.35:\cc+0.35,samples=40,smooth]
      plot (\x,{3.3+0.9*exp(-((\x-\cc)/\pw)^2)});
  }
  \draw[thick,acc] (\xa,3.3) -- (12.4,3.3) (13.1,3.3) -- (13.75,3.3) (14.45,3.3) -- (15.1,3.3) (15.8,3.3) -- (\xb-0.3,3.3);
  % bottom: measured at receiver (noisy, delayed)
  \draw[->] (\xa,1.2) -- (\xb,1.2) node[below left] {$t$};
  \node[anchor=south west,lbl] at (\xa,2.25) {measured at receiver};
  \pgfmathsetseed{7}
  \draw[black,domain=\xa+0.05:\xb-0.35,samples=240]
    plot (\x,{1.2+0.1*rand
      +0.8*exp(-((\x-12.75+\tdel)/\pw)^2)
      +0.8*exp(-((\x-12.75-\per+\tdel)/\pw)^2)
      +0.8*exp(-((\x-12.75-2*\per+\tdel)/\pw)^2)});
  % period
  \draw[<->] (12.75,4.35) -- (12.75+\per,4.35) node[midway,above] {};
  \node[above] at (12.75+0.5*\per,4.35) {$P$};
  % TOA offset
  \draw[dotted] (12.75+\per,4.2) -- (12.75+\per,0.9);
  \draw[dotted] (12.75+\per-\tdel,2.1) -- (12.75+\per-\tdel,0.9);
  \draw[<->] (12.75+\per-\tdel,0.8) -- (12.75+\per,0.8);
  \node[anchor=north,lbl] at (12.75+\per-0.5*\tdel,0.7) {$t_{\mathrm{SSB},i}-t_{\mathrm{rx},i}$};
  \node at (14.75,0.1) {(c)};
\end{scope}
\end{tikzpicture}
  \caption{Pulsar navigation in a nutshell: (a) A rotating neutron star emits radio beams along its magnetic axis, observed as one pulse per rotation. (b) A receiver at $\mathbf{x}=\mathbf{x}_\oplus+\mathbf{x}_{\mathrm{rx}}$ observes the plane wavefronts from direction $\hat{\mathbf{n}}_i$ earlier than the SSB by $\hat{\mathbf{n}}_i^{\mathsf T}\mathbf{x}/c$. (c) The offset between the predicted pulse train at the SSB and the measured one at the receiver yields the TOA measurement in \eqref{eq:toa}.}
  \label{fig:pulsar_nav}
\end{figure*}

Accurate timing, localization and navigation are paramount for modern systems. Wireless communication networks~\cite{elson2003time}, power grids~\cite{yin2020grid} and financial systems~\cite{lombardi2016accurate} rely on precise time synchronization, while autonomous platforms, such as aerial drones~\cite{fu2026comprehensiveDroneTiming,mohammadkarimi2023joint}, ground vehicles~\cite{guo2018vehicle}, ships~\cite{triantafyllou1983real} and spacecraft~\cite{montenbruck2002satellite}, require continuous estimates of their position, velocity, time and attitude with respect to a global reference frame. Terrestrial and near-Earth users obtain these estimates from Global Navigation Satellite Systems (GNSS), such as GPS, GLONASS, Galileo and BeiDou.

However, this reliance on human-made infrastructure limits both the resilience and the scalability of these systems. GNSS signals are received at very low power, and are hence vulnerable to interference, jamming and spoofing~\cite{psiaki2016spoofing}, as well as to blockage in urban canyons, indoors and underground, where inertial sensors alone drift without external corrections. Deep-space and planetary missions typically operate far beyond GNSS coverage, and combine on-board sensors, such as inertial measurement units and star trackers, with radiometric tracking from Earth-based networks, e.g., NASA's Deep Space Network (DSN)~\cite{thornton2003radiometric}. Yet the plane-of-sky position accuracy of such tracking degrades with distance~\cite{curkendall2013deltador}, and ground-station time is a scarce resource shared by a growing number of missions~\cite{nasaoig2023dsn}. Hence, resilient navigation independent of human-made references is needed, particularly as a primary means for long-duration space missions, and potentially as a complement to GNSS closer to Earth.

\subsection{Pulsars as natural beacons}
Pulsars (or rapidly rotating, highly magnetized neutron stars) offer such a natural reference. Unlike GNSS, pulsar signals cannot be switched off or altered at the source, and are available to any receiver with sufficient collecting area and integration time~\cite{Downs1974}. Pulsars could thus provide timing, localization and navigation as a common service for both terrestrial and space-based platforms. A pulsar emits beamed radiation which sweeps past the observer once per rotation, producing a periodic train of pulses~\cite{Hewish1968}. Millisecond pulsars (MSPs) are spun up by accretion from a binary companion, and have rotation periods of 1.5--30~ms, with a long-term fractional stability that rivals atomic clocks over timescales of years~\cite{becker2018pulsar}.

Consider a timing model which predicts the pulse time of arrival (TOA) at the Solar System barycenter (SSB). A receiver on board a platform (e.g., a spacecraft, an aircraft, a ship or a ground vehicle), which measures the local TOA of the $i$th pulsar, then obtains
\begin{equation}
  t_{\mathrm{SSB},i} - t_{\mathrm{rx},i}
  = \frac{\hat{\mathbf{n}}_i^{\mathsf T}\mathbf{x}}{c}
  + \Delta_{\mathrm{rel},i}
  - \Delta_{\mathrm{ISM},i}(\nu)
  - \delta t_{\mathrm{clk}}
  + \epsilon_i ,
  \label{eq:toa}
\end{equation}
where $\hat{\mathbf{n}}_i$ is the unit vector to the pulsar, $\mathbf{x}$ is the receiver position relative to the SSB, $\Delta_{\mathrm{rel},i}$ denotes the relativistic (Shapiro and Einstein) delays, $\Delta_{\mathrm{ISM},i}(\nu)$ is the frequency-dependent propagation delay through the ionized interstellar medium (ISM), $\delta t_{\mathrm{clk}}$ is the receiver clock offset and $\epsilon_i$ is the measurement noise~\cite[Section 8.2]{lorimer2005handbook}. For a terrestrial receiver, the position is decomposed as $\mathbf{x}=\mathbf{x}_\oplus(t)+\mathbf{x}_{\mathrm{rx}}$, where $\mathbf{x}_\oplus(t)$ is the barycentric position of the geocenter, which is known accurately from planetary ephemerides, and $\mathbf{x}_{\mathrm{rx}}$ is the unknown geocentric position of the receiver. Furthermore, since the ionospheric delay is also dispersive in nature, it can be absorbed into $\Delta_{\mathrm{ISM},i}(\nu)$. Note that the pulse phase is only measured modulo the pulse period. Hence, observations of at least four pulsars, together with an ambiguity resolution strategy, yield a three-dimensional position and a clock estimate, i.e., a GNSS-like solution, but now with celestial ``satellites''. Alternatively, the TOA differences between the receiver and a reference observatory can be exploited, which cancel the errors common to both, analogous to differential GNSS~\cite{adamson2022ship}.

\subsection{Long-term timing stability of pulsars}
\label{sec:stability}
The accuracy of pulsar navigation relies on the predictability of the pulse arrivals, i.e., on the long-term stability of the pulsar as a clock. The frequency stability of oscillators is typically characterized by the Allan deviation $\sigma_y(\tau)$, where $\tau$ is the averaging time~\cite{barnes1971characterization,rajan2013synchronization}. For pulsars, the related statistic $\sigma_z(\tau)$ is used~\cite{matsakis1997sigmaz}. It is computed from the cubic coefficient of third-order polynomials fitted to the timing residuals over intervals of length $\tau$. Unlike $\sigma_y(\tau)$, it is therefore insensitive to a constant frequency drift, and hence to errors in both the spin frequency and its first derivative.

\begin{figure*}[t]
  \centering
  \includegraphics[width=0.7\textwidth]{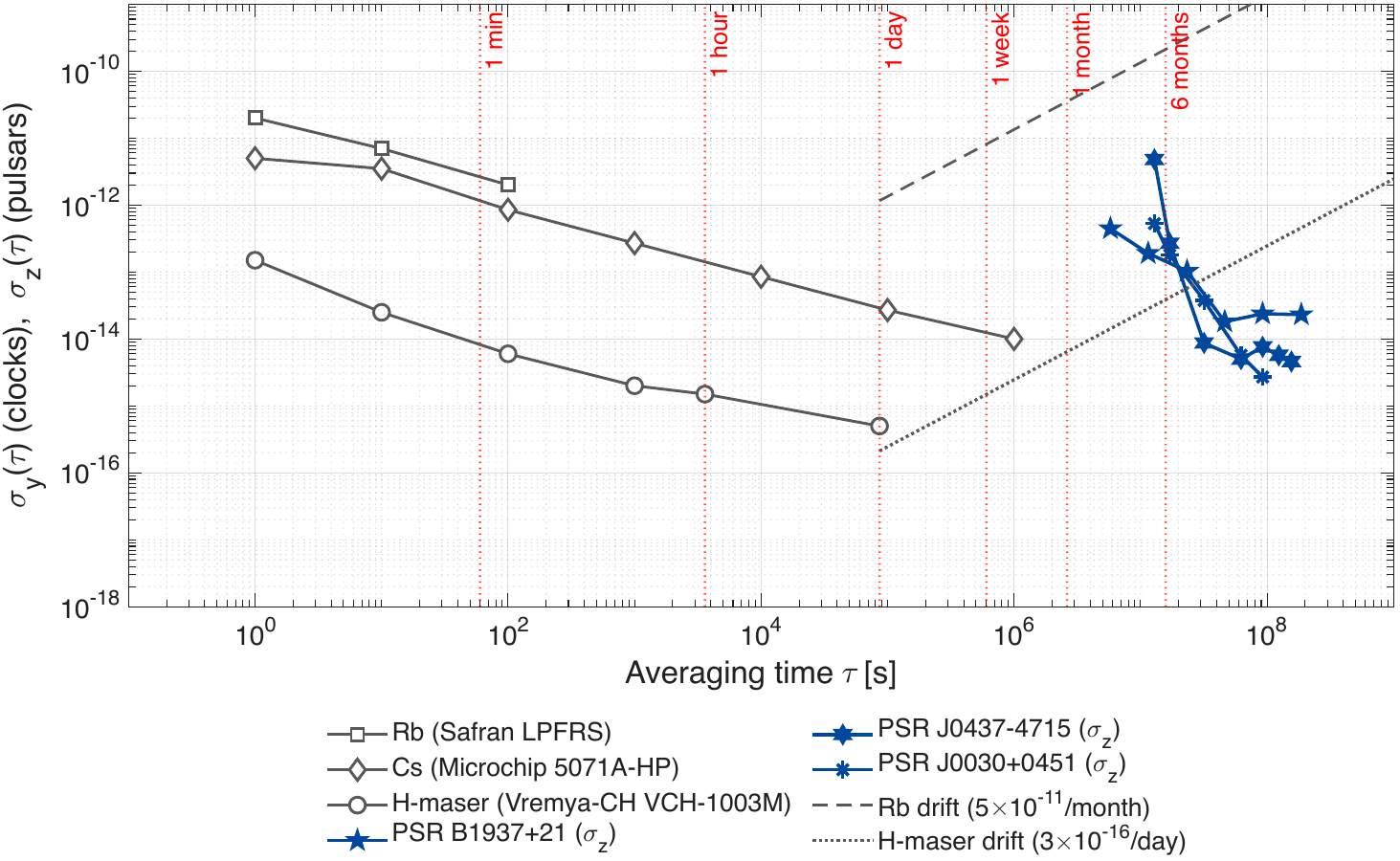}
  \caption[Frequency stability of oscillators and millisecond pulsars]{\textbf{Frequency stability of oscillators and millisecond pulsars.}
  \textbf{Clocks:} Allan deviation $\sigma_y(\tau)$ (maximum values) for a Rb standard Safran LPFRS~\cite{safran_lpfrs}, a Cs standard Microchip 5071A~\cite{microchip_5071a} and an active hydrogen maser Vremya-CH VCH-1003M~\cite{vremya_vch1003m}. Dashed and dotted lines denote the drift-limited stability $D\tau/\sqrt{2}$ of the Rb standard and the hydrogen maser, respectively, where $D$ is the linear fractional-frequency drift rate obtained from the specified aging. \textbf{Pulsars:} radio timing stability $\sigma_z(\tau)$ of PSRs~B1937$+$21, J0437$-$4715 and J0030$+$0451, digitized from Figs.~3, 7 and 6 of~\cite{zheng2024nicer}, respectively (radio data from~\cite{deneva2019nicer} for B1937$+$21 and from IPTA DR2~\cite{perera2019ipta} for the other two). Vertical red dotted lines mark 1~minute, 1~hour, 1~day, 1~week, 1~month and 6~months. Note that unlike $\sigma_y$, $\sigma_z$ is insensitive to linear frequency drift, so the two measures are not strictly equivalent.}
  \label{fig:adev}
\end{figure*}

Fig.~\ref{fig:adev} compares the manufacturer specifications of a rubidium (Rb) standard, a cesium (Cs) beam standard and an active hydrogen maser with the measured radio timing stability of three millisecond pulsars (MSPs)~\cite{deneva2019nicer,zheng2024nicer}. From seconds up to a day, atomic clocks outperform pulsars by several orders of magnitude, with the maser reaching $\sigma_y \approx 5\times10^{-16}$ at $\tau = 1$~day. However, most specifications extend only to $\tau \approx 10^2$--$10^5$~s, and at longer timescales uncalibrated frequency drift becomes a limiting factor, contributing $\sigma_y(\tau) = D\tau/\sqrt{2}$ for a linear drift rate $D$. The specified aging of the Rb standard ($5\times10^{-11}$ per month) alone yields $\sigma_y > 10^{-10}$ at half a year, and even the maser drift ($3\times10^{-16}$ per day) yields $\sigma_y > 10^{-14}$ beyond about two months.

In contrast, the stability of MSPs improves with the averaging time as long as their timing noise remains white, as shown by the radio timing of PSR~J0437$-$4715 and PSR~J0030$+$0451 with large telescopes in Fig.~\ref{fig:adev}~\cite{zheng2024nicer}. These values reflect the intrinsic rotational stability of the pulsars; with the smaller antennas suited to autonomous platforms, timing precision is limited by radiometer noise, and longer averaging is needed to reach a given stability. Nevertheless, the best atomic time scales, which are steered by primary frequency standards, are expected to remain more stable than pulsar-based time scales for averaging times up to $\tau \approx 15$~years~\cite{hobbs2020timescale}. Low-cost on-board oscillators, however, are orders of magnitude less stable than either reference over long averaging times. Pulsars therefore offer a natural means to discipline the on-board oscillator over long averaging times, while the oscillator itself provides the short-term stability. To this end, the clock offset $\delta t_{\mathrm{clk}}$ in \eqref{eq:toa} is estimated jointly with the position of the system.

\subsection{Overview}
The rest of the paper is as follows. In the following Section~\ref{sec:history}, we present a brief history of pulsar navigation, and in Section~\ref{sec:radio}, we argue the case for radio pulsars, and subsequently discuss the engineering challenges specific to the radio band. In Section~\ref{sec:subsystems} we present a high-level receiver architecture for radio pulsar navigation, followed by an example use case for a terrestrial application in Section~\ref{sec:example}, before concluding in Section~\ref{sec:conclusion}.

\section{A Brief History of Pulsar Navigation}
\label{sec:history}

Since the discovery of pulsars nearly six decades ago~\cite{Hewish1968}, their use has evolved from astrophysical probes to precise clocks and navigation beacons. Table~\ref{tab:pulsar_history} summarizes the key milestones, with a focus on pulsar navigation.

\subsection{From neutron stars to millisecond pulsars}
The existence of neutron stars was first proposed by Baade and Zwicky in 1934, who argued that supernovae mark the transition of an ordinary star into a compact object, composed mainly of neutrons~\cite{Baade1934}. More than three decades passed before such objects were observed. In 1967, Jocelyn Bell, then a graduate student working with Antony Hewish at Cambridge, noticed a periodic ``scruff'' in the chart recordings of a low-frequency radio array. The source, now known as PSR~B1919+21, emitted pulses every 1.337~s with remarkable regularity~\cite{Hewish1968}. The discovery was soon interpreted as a rotating, magnetized neutron star, and pulsars have since been studied primarily at radio wavelengths.

A second turning point was the discovery of the first millisecond pulsar (MSP), PSR~B1937+21, with a period of 1.56~ms in 1982~\cite{Backer1982}. MSPs are old neutron stars which are spun up by accretion from a binary companion. Their low levels of timing noise and rare occurrence of rotational glitches, make MSPs far more stable than ordinary pulsars, allowing their pulse arrival times to be predicted accurately over long timescales. Pulsed X-ray emission from an MSP (PSR~J0437$-$4715) was first detected by ROSAT in 1993~\cite{Becker1993}, which opened the high-energy route to MSP navigation.

\subsection{Pulsar navigation: born in the radio band}
The idea of using pulsars as time and position references originated in radio astronomy. At the Jet Propulsion Laboratory (JPL), Reichley, Downs and Morris proposed pulsar signals as clocks in 1971~\cite{Reichley1971}, and in 1974 Downs formulated the first interplanetary navigation scheme using pulsating radio sources~\cite{Downs1974}. It is worth noting that this early analysis already identified the key radio-specific challenges, namely the weak flux, the interstellar dispersion and the phase ambiguity, and predicted position errors of about 1500~km after 24~h of integration, which improved to about 150~km with an additional antenna gain of 10~dB. The JPL pulsar timing programme which followed established the TOA measurement practice, on which later work relies~\cite{Downs1983}.

\begin{table*}[!t]
\centering
\caption{A chronological evolution of Pulsar Navigation over the last 60 years}
\label{tab:pulsar_history}
\renewcommand{\arraystretch}{1.1}
\begin{tabular}{|p{1.2cm}|p{1.6cm}|p{8cm}|p{4.8cm}|}
\hline
\textbf{Year} & \textbf{Type} & \textbf{Milestone} & \textbf{Author(s)} \\ \hline
1967--68 & Radio & Discovery of the first pulsar (PSR B1919+21) & Hewish, Bell \textit{et al.} \cite{Hewish1968} \\ \hline
1971 & Radio & Pulsar signals proposed as clocks & Reichley, Downs \& Morris (JPL) \cite{Reichley1971} \\ \hline
1974 & Radio & First interplanetary navigation concept & Downs (JPL) \cite{Downs1974} \\ \hline
1981 & X-ray & Navigation with a small on-board detector & Chester \& Butman (JPL) \cite{Chester1981} \\ \hline
1982 & Radio & Discovery of the first millisecond pulsar (PSR B1937+21) & Backer \textit{et al.} \cite{Backer1982} \\ \hline
1983 & Radio & JPL pulsar timing observations; geocentric TOA methodology & Downs \& Reichley (JPL) \cite{Downs1983} \\ \hline
1993 & X-ray & First detection of pulsed emission from an MSP (ROSAT) & Becker \& Tr\"umper \cite{Becker1993} \\ \hline
1993--96 & X-ray & Navigation studies for the NRL USA experiment & Wood \cite{Wood1993}; Hanson \cite{Hanson1996} \\ \hline
1999 & X-ray & Timing experiment launched on ARGOS & NRL \cite{Wood1993} \\ \hline
2005 & X-ray & XNAV measurement models and filtering framework & Sheikh \cite{Sheikh2005} \\ \hline
2008--23 & Gamma-ray & Fermi-LAT launched; blind-search for radio-quiet pulsars & Fermi-LAT Collaboration \cite{Abdo2009,smith2023fermi3pc} \\ \hline
2012 & Radio & Matched-filter based Pulsar detection proposed & Heusdens \textit{et al.} \cite{heusdens2012match} \\ \hline
2014 & Radio & PulsarPlane navigation study for aircraft & Buist \textit{et al.} \cite{buist2014pulsarplane} \\ \hline
2015 & Radio & Detection and estimation of pulsar signals for navigation & Kabakchiev \textit{et al.} \cite{kabakchiev2015detection} \\ \hline
2016 & X-ray & XPNAV-1 navigation test satellite launched & CAST (China) \cite{huang2019pulsar} \\ \hline
2017--18 & X-ray & SEXTANT/NICER: first in orbit real-time pulsar nav. & NASA GSFC \cite{winternitz2016sextant} \\ \hline
2023 & Gamma-ray & Crab navigation with Fermi/GBM data & Luo \textit{et al.} \cite{luo2023pulsar} \\ \hline
2023 & Optical & Deep-space navigation with optical pulsars & Zoccarato \textit{et al.} \cite{zoccarato2023deep} \\ \hline
2023 & X-ray & PODIUM pulsar navigation unit (ESA) & Cacciatore \textit{et al.} \cite{cacciatore2023podium} \\ \hline
\end{tabular}
\end{table*}

\subsection{The shift to X-rays and gamma rays}
Since the radio pulsars known at the time required large antennas, Chester and Butman proposed to use X-ray pulsars instead in 1981, and estimated an accuracy of about 150~km after 24~h with a modest detector~\cite{Chester1981}. At the Naval Research Laboratory (NRL), navigation studies for the Unconventional Stellar Aspect (USA) X-ray timing experiment~\cite{Wood1993}, and the principles of X-ray navigation developed by Hanson~\cite{Hanson1996}, led to the launch of USA on board the ARGOS satellite in 1999. Subsequently, an ESA Ariadna study assessed the feasibility of pulsar-based spacecraft navigation in 2004~\cite{Sala2004}, and Sheikh formalized the measurement models and the filtering framework for X-ray navigation (XNAV)~\cite{Sheikh2005}.

In-orbit demonstrations followed in the 2010s. In November 2016, China launched the XPNAV-1 technology satellite, which observed the Crab pulsar and several other pulsars using a grazing-incidence X-ray detector~\cite{huang2019pulsar}. In November 2017, the NASA SEXTANT experiment~\cite{winternitz2016sextant} used the NICER instrument on board the International Space Station to perform the first autonomous, real-time pulsar-based navigation in space, with errors converging below 10~km~\cite{winternitz2018sextant}. This line of work has been continued by studies on optical pulsars~\cite{zoccarato2023deep} and on compact X-ray navigation units for science missions~\cite{cacciatore2023podium}.

Gamma-ray and optical~\cite{zoccarato2023deep} variants have also been studied, and comprehensive reviews are given in~\cite{becker2018pulsar}. Gamma-ray pulsar navigation has, to the best of our knowledge, only been demonstrated using the Crab pulsar in hard X-ray and soft gamma-ray data of the Fermi Gamma-ray Burst Monitor, which yielded an accuracy of approximately 20~km after 16 days of observations~\cite{luo2023pulsar}. A brief comparison of features of various bands from a navigation perspective is shown in Table~\ref{tab:pulsars}.

\subsection{The return of radio}
Although pulsar navigation was first proposed for radio pulsars~\cite{Downs1974}, the radio approach received little attention in the following decades, as the large antennas required shifted the focus towards X-ray pulsars. Interest has revived since the early 2010s, driven by progress in low-noise receivers, digital signal processing and array technology~\cite{buist2011overview}. In the Netherlands, matched-filter acquisition schemes~\cite{heusdens2012match} and the PulsarPlane feasibility study on radio pulsar navigation for aircraft~\cite{buist2014pulsarplane} were followed by radar-based detection and estimation of pulsar signals~\cite{kabakchiev2015detection}.

Kabakchiev \textit{et al.} analyzed the relation between the receiver SNR, the integration time and the TOA accuracy for vehicles equipped with small antennas, i.e., with an area of up to tens of square meters~\cite{kabakchiev2023vehicles}. For maritime navigation, Adamson proposed pulsar TOA differences with respect to a reference observatory as an alternative to the sextant, and reported a simulated position accuracy of about 1.1~km using four pulsars~\cite{adamson2022ship}. On the ground, Han \textit{et al.} estimated the position of the 64~m Parkes radio telescope using MSP observations, with a best accuracy of about 10~m~\cite{han2020ground}. Beyond positioning, pulsars have also been proposed as an alternative timing source for power grid synchronization~\cite{yin2020grid}. In the following section, we further motivate the importance of radio pulsar navigation, which is the focus of this study.

\section{Radio Pulsar Navigation}
\label{sec:radio}

\subsection{Motivation}
\label{sec:motivation_radio}
In this section, we argue that radio pulsars deserve renewed attention for both terrestrial and space-based navigation, and we present five reasons in support. We then discuss the challenges specific to the radio band, which motivate the receiver design in Section~\ref{sec:subsystems}.

\subsubsection{Population and geometry}
The radio band contains more than an order of magnitude more pulsars than either of the high-energy bands, including several hundred MSPs distributed over the whole sky (see Table~\ref{tab:pulsars}). A larger candidate set enables the selection of pulsars which minimize the geometric dilution of precision (GDOP), provides redundancy against the loss of individual sources, and supports integrity monitoring in the GNSS sense. In contrast, only a handful of MSPs, among the $\sim10^2$ known, are bright enough in the X-ray band to be useful, which fixes the geometry and leaves little margin.

\subsubsection{Timing precision and ephemeris infrastructure}
The navigation performance is bounded by the accuracy of the timing model in \eqref{eq:toa}. The best radio MSPs are routinely timed at the 10--100~ns level by pulsar timing arrays, which maintain the ephemerides as a by-product of gravitational wave searches~\cite{becker2018pulsar}. These ground facilities are long-lived and independent of any single space mission, and high-energy timing solutions are themselves often anchored to radio ephemerides. Therefore, a radio navigator observes the same signal, in the same band, as the infrastructure which maintains its reference models.

\begin{table*}[t]
\caption{Comparison of Pulsar Observing Bands from a Navigation Perspective, with a focus on MSPs}
\label{tab:pulsars}
\centering
\renewcommand{\arraystretch}{1.15}
\begin{tabular}{|p{3.0cm}|p{4cm}|p{4cm}|p{4cm}|}
\hline
\textbf{Feature} & \textbf{Radio} & \textbf{X-ray} & \textbf{Gamma-ray} \\ \hline
Band (typical) & 0.1--10~GHz & $\approx 5{\times}10^{16}-3{\times}10^{18}$~Hz ($0.2-12$~keV) & $\approx 2{\times}10^{22}-2{\times}10^{25}$~Hz ($0.1-100$~GeV) \\ \hline
Known pulsars & $>3700$~\cite{manchester2005atnf} & $\sim 10^2$ with pulsed emission & $\sim$300~\cite{smith2023fermi3pc} \\ \hline
Periods of MSPs & 1.5--30~ms & 1.5--5~ms & 1.5--10~ms \\ \hline
Typical flux & 0.1--100~mJy at 1.4~GHz (few Jy for the brightest) & $10^{-13}$--$10^{-11}$~erg\,cm$^{-2}$\,s$^{-1}$ ($\approx$\,3.5\,nJy--0.35\,$\mu$Jy) & $10^{-12}$--$10^{-10}$~erg\,cm$^{-2}$\,s$^{-1}$ ($\approx$\,4--400\,fJy) \\ \hline
Measured quantity & Coherent electric-field voltage (amplitude and phase) & Individual photon arrival times & Individual photon arrival times \\ \hline
Best timing precision & $\sim$10--100~ns & $\sim$1~$\mu$s & $\sim$1--10~$\mu$s \\ \hline
Earth's atmosphere & Transparent & Opaque & Opaque \\ \hline
Propagation effects & Dispersion, scattering, scintillation & Negligible & Negligible \\ \hline
Detectable distance & $\sim 50-60$~kpc & Mostly $\le$ few kpc & Mostly $\le$ few kpc \\ \hline
\end{tabular}
\end{table*}

\subsubsection{Signal coherence and signal processing toolbox}
Radio receivers sample the electric field, preserving both amplitude and phase. This enables coherent dedispersion~\cite{hankins1975pulsar}, matched filtering and folding for acquisition~\cite{heusdens2012match,kabakchiev2015detection}, array beamforming, interferometry, and optimal joint delay-Doppler estimation. In contrast, X-ray and gamma-ray navigation rely on sparse photon arrival times, where the TOA accuracy is limited by the number of pulsed photons collected. Radio navigation thus maps naturally onto advanced statistical signal processing and modern machine learning tools, including GPU-accelerated detection~\cite{white2025pulscan}, which help alleviate the limitations of radio pulsars.

\subsubsection{Ground testability and terrestrial use}
Since the atmosphere is largely transparent at radio frequencies, complete receiver chains, from antenna to navigation solution, can be validated on Earth with real celestial signals before deployment on spacecraft or on lunar and planetary landers. In contrast, X-ray and gamma-ray sensors can only be validated end-to-end with such signals above the atmosphere. With sufficiently compact antennas, radio solutions could also serve terrestrial platforms, e.g., ships, aircraft and, in the longer term, ground vehicles and drones.

\subsubsection{Technology maturity, scalability and integration}
Radio front ends, software-defined radios and phased arrays benefit from decades of investment in communications, radar and radio astronomy. Collecting area is inexpensive at radio frequencies, e.g., using wire or patch arrays and deployable reflectors, whereas X-ray instruments typically require precision grazing-incidence optics. Furthermore, digital multi-beamforming enables simultaneous tracking of several pulsars, as opposed to the sequential pointing of single-aperture X-ray instruments. Finally, pulsar receivers can share apertures, frequency references and processing hardware with communication and radiometric tracking payloads, easing integration on platforms that already carry large antennas, e.g., for deep-space missions~\cite{chen2020aspects}.

\subsection{Challenges specific to radio pulsars}
\label{sec:challenges}
The fundamental challenge of radio pulsars is their weak received signal. The achievable signal-to-noise ratio (SNR) is given by the radiometer equation~\cite[Section A1.21]{lorimer2005handbook}
\begin{equation}
  \mathrm{SNR} = \frac{A_{\mathrm e} S}{2 k_{\mathrm B} T_{\mathrm{sys}}}
  \sqrt{N_{\mathrm p}\, t_{\mathrm{obs}}\, \Delta\nu}\,
  \sqrt{\frac{P-W}{W}},
  \label{eq:radiometer}
\end{equation}
where $A_{\mathrm e}$ is the effective area, $S$ the mean flux density, $k_{\mathrm B}$ the Boltzmann constant, $T_{\mathrm{sys}}$ the system temperature, $N_{\mathrm p}$ the number of polarizations, $t_{\mathrm{obs}}$ the integration time, $\Delta\nu$ the bandwidth, $P$ the period and $W$ the pulse width.

For instance, a 10~mJy MSP with $P=3$~ms and a 10\% duty cycle, observed with $A_{\mathrm e}=100$~m$^2$, $T_{\mathrm{sys}}=50$~K, $\Delta\nu=400$~MHz, $N_{\mathrm p}=2$ and $t_{\mathrm{obs}}=600$~s, yields $\mathrm{SNR}\approx 15$. The rule of thumb $\sigma_{\mathrm{TOA}} \approx W/\mathrm{SNR}$ then implies $\sigma_{\mathrm{TOA}}\approx 20~\mu$s, i.e., a range error of about 6~km per pulsar. Collecting area, integration time and processing gain are thus the key design trade-offs, as discussed in later sections.

In addition, the interstellar medium (ISM) causes scattering, scintillation and a dispersive delay $\Delta_{\mathrm{ISM}} \approx 4.15$~ms~DM $(\nu/\mathrm{GHz})^{-2}$~\cite{lorimer2005handbook}, where the dispersion measure (DM), in pc~cm$^{-3}$, varies over time. Finally, platform motion induces a time-varying Doppler shift, and radio-frequency interference (RFI) contaminates even protected bands~\cite{leshem2000rfi}.

These challenges map onto classical detection and estimation problems: the low SNR calls for weak-signal detection and multi-channel (array) processing, the propagation effects and platform motion for joint estimation of delay, Doppler and dispersion measure, and RFI for robust estimation. Moreover, since pulses are indistinguishable from one another, the measured delays are ambiguous by an integer number of pulse periods, which calls for ambiguity resolution within sequential state estimation. Statistical signal processing tools which have also been explored for X-ray pulsar navigation~\cite{cacciatore2023podium}, are therefore well suited to help bridge the gap between the promise of radio pulsar navigation and a deployable system~\cite{tome2022radio}.

\begin{figure*}[t]
  \centering
  \resizebox{0.9\textwidth}{!}{\begin{tikzpicture}[
  font=\footnotesize,
  >={Stealth[length=2mm]},
  blk/.style={draw,thick,rounded corners=2pt,align=center,
              minimum width=2.45cm,minimum height=1.25cm,fill=blue!6},
  aux/.style={draw,rounded corners=2pt,align=center,
              minimum width=2.4cm,minimum height=0.8cm,fill=gray!10},
  snr/.style={align=center,font=\scriptsize,text=blue!60!black},
  lbl/.style={font=\scriptsize\bfseries},
  dim/.style={midway,above=2pt,font=\scriptsize,align=center},
  sig/.style={->,thick},
  ctl/.style={->,dashed},
  fb/.style={->,dashed,blue!60!black},
]
% --- main chain -------------------------------------------------------
\node[blk] (A) at (0,0)    {RF front ends\\(LNA, filtering)};
\node[blk] (B) at (3.3,0)  {Digitization,\\channelization,\\RFI mitigation};
\node[blk] (C) at (6.6,0)  {Array processing,\\pulsar-gated\\beamforming};
\node[blk] (D) at (9.9,0)  {Dedispersion,\\folding and\\matched filtering};
\node[blk] (E) at (13.2,0) {Navigation filter\\and clock\\estimation};
\foreach \n in {A,B,C,D,E}
  \node[lbl,anchor=south west] at (\n.north west) {\n};

% antenna elements, each with its own RF chain
\foreach \k in {-0.45,-0.15,0.15,0.45}{
  \draw[fill=white] ($(A.west)+(-0.64,\k-0.09)$) rectangle ++(0.18,0.18);
  \draw ($(A.west)+(-0.46,\k)$) -- ($(A.west)+(0,\k)$);
}
\node[font=\scriptsize,anchor=south,align=center] at ($(A.west)+(-0.55,0.6)$)
  {$N$ antenna\\elements};

\draw[sig] (A) -- (B) node[dim]{$N N_{\mathrm p}$};
\draw[sig] (B) -- (C) node[dim]{$N N_{\mathrm p}$\\$\times N_{\mathrm{ch}}$};
\draw[sig] (C) -- (D) node[dim]{$K N_{\mathrm p}$\\$\times N_{\mathrm{ch}}$};
\draw[sig] (D) -- (E) node[dim]{$K$\\TOAs};
% outputs: position, velocity, attitude, clock offset
\draw[sig] (E.east) -- ++(0.3,0) node[right,align=left,font=\scriptsize]
  {$\hat{\mathbf{x}},\hat{\dot{\mathbf{x}}}$\\$\hat{\mathbf{q}}$\\$\widehat{\delta t}_{\mathrm{clk}}$};
  
% --- auxiliary blocks -------------------------------------------------
\node[aux] (OSC) at (3.3,2.0) {On-board oscillator\\(sampling clock, time tags)};
\node[aux] (IMU) at (6.6,2.0) {IMU and attitude\\reference};
\node[aux] (TM)  at (9.9,2.0) {Pulsar directions,\\timing models, DM};
\draw[ctl] (OSC) -- (B);
% two-way: attitude prior to the array, attitude estimate from the array
\draw[ctl,<->] (IMU) -- (C) node[midway,left,font=\scriptsize]{attitude};
\draw[ctl] (TM) -- (D);
\draw[ctl] ($(TM.south)+(-0.9,0)$) |- (8.0,1.2) -| ($(C.north)+(0.8,0)$);
\draw[ctl] (TM.east) -| ($(E.north)+(-0.5,0)$);
\draw[ctl] (IMU.north) |- (9.9,2.75)
  node[pos=0.75,above=-1pt,font=\scriptsize]{platform motion, attitude}
  -| (E.north);
\draw[ctl] ($(E.north)+(0.5,0)$) |- (8.25,3.25)
  node[pos=0.75,above=-1pt,font=\scriptsize]{clock correction}
  -| (OSC.north);

% --- feedback from navigation filter ----------------------------------
\draw[fb] (E.south) |- (9.9,-1.15) -| (C.south);
\draw[fb] (9.9,-1.15) -- (D.south);
\fill[blue!60!black] (9.9,-1.15) circle (1.2pt);
\node[font=\scriptsize,text=blue!60!black,anchor=north] at (9.9,-1.2)
  {predicted pulse phase and Doppler (gating, folding)};

% --- terms of the array radiometer equation ---------------------------
\foreach \n/\t in {A/{$A_{\mathrm{el}}$, $T_{\mathrm{sys}}$,\\$N_{\mathrm p}$, $\Delta\nu$},
                   B/{$\Delta\nu_{\mathrm{eff}}$, $\beta$,\\sampling time ($W_{\mathrm{eff},i}$)},
                   C/{$N$, $\eta_i$, $t_{\mathrm{obs},i}$,\\RFI nulling},
                   D/{$W_{\mathrm{eff},i}$\\(residual dispersion)},
                   E/{$W_{\mathrm{eff},i}$ via feedback\\(residual Doppler)}}
  \node[snr] at ($(\n)+(0,-2.1)$) {\t};
\node[font=\scriptsize\itshape,text=blue!60!black,anchor=west,inner xsep=0pt]
  at (-2.0,-2.1) {SNR terms:};
\end{tikzpicture}}
  \caption{Receiver chain for radio pulsar navigation with $N$ antenna elements, $N_{\mathrm p}$ polarizations, $N_{\mathrm{ch}}$ frequency channels and $K$ pulsars. Solid arrows denote the signal path, and dashed arrows the auxiliary and feedback information. The array provides an attitude estimate from the pulsar steering vectors, which is fused with the IMU. The outputs are the position $\hat{\mathbf{x}}$, velocity $\hat{\dot{\mathbf{x}}}$, attitude $\hat{\mathbf{q}}$ and clock offset $\widehat{\delta t}_{\mathrm{clk}}$. The bottom row lists the terms of \eqref{eq:snr_array} affected by each subsystem.}
  \label{fig:receiver_chain}
\end{figure*}
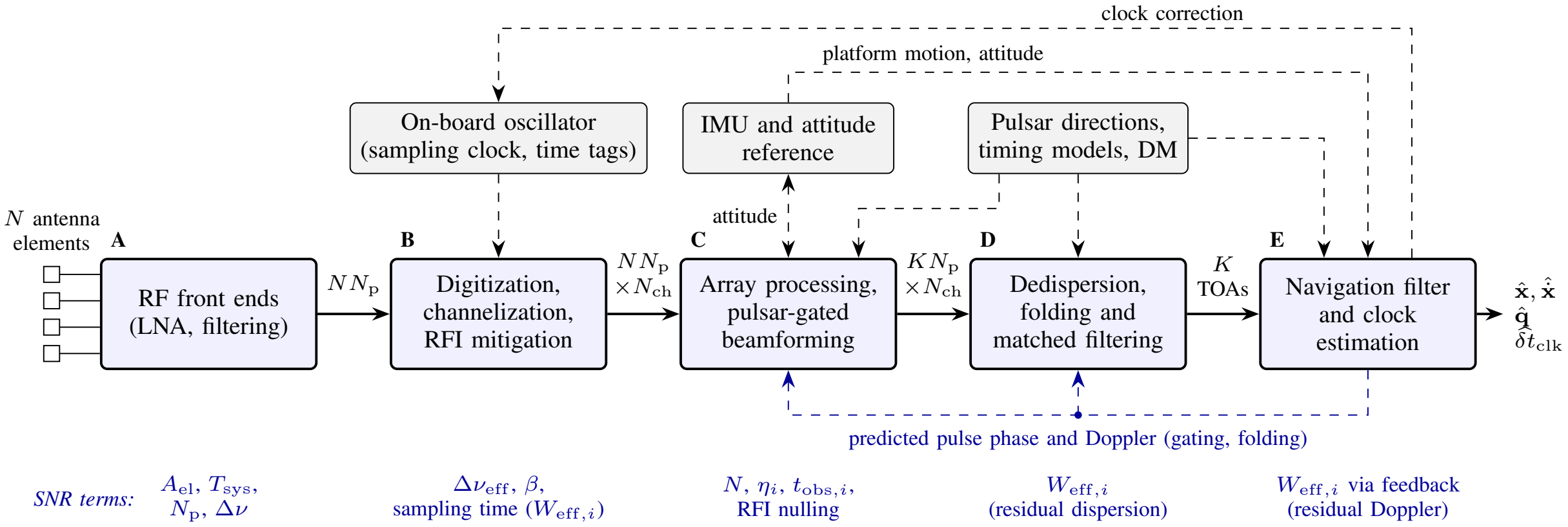

\section{Receiver Architecture}
\label{sec:subsystems}
In this section, we discuss the key subsystems of a radio pulsar navigation receiver, following the signal processing chain in Fig.~\ref{fig:receiver_chain}. Since detecting the weak pulsar signal is the primary challenge, we relate the subsystems to the radiometer equation \eqref{eq:radiometer}, which we extend to an array of $N$ coherently combined elements observing multiple pulsars over a total duration $T$. For the $i$th pulsar, the effective area becomes $A_{\mathrm e}=\eta_i N A_{\mathrm{el}}$, where $A_{\mathrm{el}}=\lambda^2 G_{\mathrm{el}}/(4\pi)$ is the effective area of an element with broadside gain $G_{\mathrm{el}}$ at wavelength $\lambda$, and $\eta_i\le 1$ is the beamformer efficiency, which accounts for calibration errors and the projection loss towards the pulsar. The SNR of the $i$th pulsar is then~\cite[(A1.14), (A1.19)--(A1.22)]{lorimer2005handbook}
\begin{equation}
  \mathrm{SNR}_i = \frac{\eta_i\, N A_{\mathrm{el}}\, S_i}{2 k_{\mathrm B}\,\beta\, T_{\mathrm{sys}}}
  \sqrt{N_{\mathrm p}\, t_{\mathrm{obs},i}\, \Delta\nu_{\mathrm{eff}}}\,
  \sqrt{\frac{P_i-W_{\mathrm{eff},i}}{W_{\mathrm{eff},i}}},
  \label{eq:snr_array}
\end{equation}
where $\beta\ge 1$ is the digitization loss, $t_{\mathrm{obs},i}\le T$ is the integration time per pulsar, $\Delta\nu_{\mathrm{eff}}\le\Delta\nu$ is the bandwidth remaining after RFI mitigation, and $W_{\mathrm{eff},i}\ge W_i$ is the effective pulse width, including scattering, the sampling time, and residual dispersion and Doppler smearing. We assume an element spacing, typically of at least $\lambda/2$, for which the effective areas do not overlap.

The beam-equivalent system noise temperature $T_{\mathrm{sys}}$ includes the sky noise weighted by the array beam~\cite{lorimer2005handbook,thompson2017interferometry} and the receiver noise, including mutual coupling between elements~\cite{warnick2010unified}. Although $T_{\mathrm{sys}}$ generally varies with direction, we assume it equal for all pulsars, which is reasonable when direction-independent receiver noise dominates. If the noise is also uncorrelated and of equal power across elements, the SNR grows linearly with $N$~\cite{thompson2017interferometry}. The subsystems up to pulse detection either improve a term in \eqref{eq:snr_array} or limit its degradation, while the subsequent ones convert the SNR into TOA and navigation accuracy.

\subsection{Antenna and RF front end}
\label{sec:antenna}
The antenna and RF front end, shown in block A of Fig.~\ref{fig:receiver_chain}, determine the ratio of the effective area to the system temperature in \eqref{eq:snr_array}. Unlike single-dish radio telescopes, a navigation receiver can be realized as a phased array of $N$ low-gain elements, e.g., patches or dipoles, similar to arrays used for pulsar observations in radio astronomy~\cite{stappers2011lofar,chime2021pulsar}. Each element observes a large fraction of the sky, and the collecting area is recovered coherently in the beamformer (see Section~\ref{sec:beamforming}). The element pattern and mutual coupling determine the scan loss, and hence $\eta_i$, while thermal emission from the ground increases $T_{\mathrm{sys}}$, which a ground plane mitigates. The receiver noise is dominated by the first amplification stage, and hence a low-noise amplifier (LNA) is placed directly at each element to minimize preceding losses.

Dual-polarized elements yield $N_{\mathrm p}=2$, and a wideband front end increases $\Delta\nu$. Vivaldi (tapered-slot) elements and bow-tie dipoles offer a large $\Delta\nu$, whereas low-profile patches are easier to integrate conformally on a vehicle or spacecraft, but have a smaller bandwidth. The observing frequency is a further trade-off. At higher frequencies, most pulsars are weaker, and a fixed aperture with $\lambda/2$ spacing requires more elements, as $N\propto\nu^2$. At lower frequencies, the Galactic background increases steeply, as do the dispersive delay in \eqref{eq:toa}, which scales with $\nu^{-2}$, and scattering, which is steeper still~\cite[Sec.~4.2]{lorimer2005handbook}. Together, these effects favor frequencies of the order of 1~GHz.

\subsection{Digitization, channelization and RFI mitigation}
\label{sec:preprocessing}
The signal of each element and polarization is digitized with sufficient dynamic range to limit the digitization loss $\beta$ and to remain linear under strong RFI. The sampling clock and time tags are derived from the on-board oscillator, whose offset $\delta t_{\mathrm{clk}}$ is estimated in the navigation filter (see Section~\ref{sec:navfilter}). The signal is then split into $N_{\mathrm{ch}}$ frequency channels, e.g., using a polyphase filterbank, which enables narrowband beamforming, dispersion correction and RFI mitigation per channel, at the cost of a time resolution limited to the inverse channel bandwidth, which contributes to $W_{\mathrm{eff},i}$. Since flagging contaminated channels and samples reduces $\Delta\nu_{\mathrm{eff}}$ and $t_{\mathrm{obs},i}$ in \eqref{eq:snr_array}, RFI is preferably suppressed spatially by the array, as in radio astronomy~\cite{leshem2000rfi}, and only the residual is flagged. Alternatively, beamforming with true time delays before channelization requires only $K$ instead of $N$ channelizers per polarization, but forgoes per-channel calibration, interference nulling and pulsar-gated covariance estimation.

\subsection{Array processing and beamforming}
\label{sec:beamforming}
A beamformer combines the $N$ element signals of each channel coherently, yielding the effective area $\eta_i N A_{\mathrm{el}}$ in \eqref{eq:snr_array}, where $\eta_i$ depends on the calibration of the complex element gains~\cite{wijnholds2010calibration}. By applying $K$ sets of weights to the same samples, $K$ beams are formed simultaneously towards pulsars within the field of view of the elements, as is routine in radio astronomy~\cite{stappers2011lofar,chime2021pulsar}. Each pulsar is thus observed during the full duration, i.e., $t_{\mathrm{obs},i}=T$ instead of $T/K$ for sequential pointing, which yields an SNR gain of $\sqrt{K}$. Furthermore, nulls can be steered towards interferers~\cite{leshem2000rfi}, which preserves $\Delta\nu_{\mathrm{eff}}$ at the cost of a small loss in $\eta_i$. In the following subsection, we derive how, for sufficiently bright pulsars, the weights can be estimated from the pulses themselves, without knowledge of the platform attitude or the array calibration.

\subsection{Signal model and pulsar-gated beamforming}
\label{sec:multibeam}
We now derive how the pulses of each pulsar can be exploited to estimate its steering vector, and hence to form a beam towards it, even under strong RFI.

\subsubsection{Signal model}
Consider a frequency channel centered at $\nu$ with bandwidth $\Delta\nu_{\mathrm{ch}}\ll c/D$, where $D$ is the largest dimension of the array, such that the narrowband model holds. For a single polarization, the $N\times 1$ array output at sample $\ell$ is
\begin{equation}
  \mathbf{y}[\ell] = \sum_{i=1}^{K} \mathbf{a}_i\, s_i[\ell] + \mathbf{A}_{\mathrm{r}}\,\mathbf{r}[\ell] + \mathbf{n}[\ell],
  \label{eq:array_model}
\end{equation}
where $\mathbf{a}_i=\mathbf{a}(\boldsymbol{\theta}_i)$ is the steering vector towards the $i$th pulsar with body-frame direction $\boldsymbol{\theta}_i$, including the complex element gains, $\mathbf{A}_{\mathrm{r}}$ and $\mathbf{r}[\ell]$ collect the steering vectors and waveforms of the interferers, and $\mathbf{n}[\ell]$ is zero-mean stationary noise with covariance $\mathbf{R}_n\succ\mathbf{0}$, which accounts for correlated sky noise and mutual coupling. Pulsar emission is well modeled as amplitude-modulated noise~\cite{rickett1975amplitude}, i.e., $s_i[\ell]$ is a zero-mean, circularly-symmetric complex Gaussian process with $\mathbb{E}\{|s_i[\ell]|^2\} = \sigma_i^2\, g_i(\phi_i[\ell])$, where $g_i(\cdot)$ is the pulse profile normalized to unit peak and $\phi_i[\ell]\in[0,1)$ is the rotational phase. The phase is predicted from the timing model, corrected for the dispersive delay in the channel and the propagation delay to the receiver position predicted by the navigation filter, whose line-of-sight error must be well below $cW_{\mathrm{eff},i}$. We assume that (i) the pulsar signals, interference and noise are mutually independent, (ii) the interference power is not periodic at $P_i$ or its harmonics, and (iii) $\mathbf{a}_i$ is constant over the averaging interval, after compensating for the platform and Earth rotation using the IMU.

\begin{table}[t]
\caption{Contribution of each subsystem to the SNR in \eqref{eq:snr_array}}
\label{tab:snr_levers}
\centering
\renewcommand{\arraystretch}{1.15}
\begin{tabular}{|p{2.1cm}|p{1.6cm}|p{3.6cm}|}
\hline
\textbf{Subsystem} & \textbf{Term} & \textbf{Mechanism} \\ \hline
Antenna and RF front end & $A_{\mathrm{el}}$, $T_{\mathrm{sys}}$, $N_{\mathrm p}$, $\Delta\nu$ & LNA at each element, dual polarization, wideband elements \\ \hline
Digitization and channelization & $\beta$, $\Delta\nu_{\mathrm{eff}}$ & Multi-bit sampling, excision of the residual RFI only \\ \hline
Array processing & $\eta N A_{\mathrm{el}}$, $t_{\mathrm{obs},i}$, $\Delta\nu_{\mathrm{eff}}$ & Pulsar-gated, calibration-free beamforming, $K$ simultaneous beams ($\sqrt{K}$ gain), spatial nulling \\ \hline
Dedispersion, folding and matched filtering & $W_{\mathrm{eff},i}$ & Coherent dedispersion, Doppler-aided folding, template matching \\ \hline
Navigation filter & $t_{\mathrm{obs},i}$, $W_{\mathrm{eff},i}$ & Phase prediction for gating and folding \\ \hline
\end{tabular}
\end{table}

\subsubsection{Pulsar gating}
Let $\mathcal{L}_{\mathrm{on},i}$ and $\mathcal{L}_{\mathrm{off},i}$ denote the sets of samples for which $\phi_i[\ell]$ falls in the on-pulse and off-pulse windows of the $i$th pulsar. We define the gated covariance matrix
\begin{equation}
  \mathbf{R}_{\mathrm{on},i} = \lim_{L\to\infty}\frac{1}{|\mathcal{L}_{\mathrm{on},i}|}\sum_{\ell\in\mathcal{L}_{\mathrm{on},i}} \mathbb{E}\{\mathbf{y}[\ell]\mathbf{y}^{\mathsf H}[\ell]\},
  \label{eq:gated_def}
\end{equation}
and analogously $\mathbf{R}_{\mathrm{off},i}$, where $L$ is the total number of samples. Since only the power of the $i$th pulsar varies with $\phi_i$, the noise, the interferers and, for incommensurate periods, all other pulsars contribute equally to both averages. Hence,
\begin{equation}
  \mathbf{D}_i = \mathbf{R}_{\mathrm{on},i} - \mathbf{R}_{\mathrm{off},i}
  = \rho_i\, \mathbf{a}_i\mathbf{a}_i^{\mathsf H},
  \label{eq:gated_cov}
\end{equation}
where $\rho_i=\sigma_i^2 (\bar{g}_{\mathrm{on},i} - \bar{g}_{\mathrm{off},i}) > 0$, with $\bar{g}_{\mathrm{on},i}$ and $\bar{g}_{\mathrm{off},i}$ the mean profile values in the respective windows. The difference $\mathbf{D}_i$ is thus rank-one for any array geometry and noise covariance, and its principal eigenvector yields $\mathbf{a}_i$ up to a complex scaling. Pulsar gating is routinely used in radio interferometry~\cite{mcgary2001gating}, and \eqref{eq:gated_cov} exploits the cyclostationarity of pulsar signals~\cite{demorest2011cyclic}, a property also used for blind adaptive beamforming~\cite{agee1990score} and signal-selective direction finding~\cite{gardner1991cyclo}.

\subsubsection{Whitened gating and beamforming}
In practice, $\mathbf{D}_i$ is estimated from the sample covariance matrices $\hat{\mathbf{R}}_{\mathrm{on},i}$ and $\hat{\mathbf{R}}_{\mathrm{off},i}$, and the finite-sample residual of a strong interferer can dominate the weak pulsar. We therefore whiten the on-pulse with the off-pulse covariance, akin to generalized eigenvalue beamforming~\cite{vantrees2002optimum} and spatial RFI mitigation~\cite{leshem2000rfi}. Since $\mathbf{R}_{\mathrm{on},i}=\mathbf{R}_{\mathrm{off},i}+\rho_i\mathbf{a}_i\mathbf{a}_i^{\mathsf H}$, the principal generalized eigenvector of $(\mathbf{R}_{\mathrm{on},i},\mathbf{R}_{\mathrm{off},i})$ satisfies $\mathbf{u}_i\propto\mathbf{R}_{\mathrm{off},i}^{-1}\mathbf{a}_i$. With $\hat{\mathbf{u}}_i$ its sample estimate, the steering vector is estimated, up to a complex scaling, as
\begin{equation}
  \hat{\mathbf{a}}_i = \hat{\mathbf{R}}_{\mathrm{off},i}\hat{\mathbf{u}}_i.
  \label{eq:gevd_steer}
\end{equation}
Moreover, $\mathbf{w}_i=\hat{\mathbf{u}}_i\propto\hat{\mathbf{R}}_{\mathrm{off},i}^{-1}\hat{\mathbf{a}}_i$ is itself the beamformer towards the $i$th pulsar, which maximizes the on-pulse to off-pulse power ratio, and is equivalent to the minimum variance distortionless response (MVDR) beamformer up to scaling. It requires only the predicted pulse phase, and neither the body-frame direction of the pulsar nor a calibrated array. Conversely, $\hat{\mathbf{a}}_i$ yields the complex element gains for a known direction, or, for a calibrated array~\cite{wijnholds2010calibration}, the direction
\begin{equation}
  \hat{\boldsymbol{\theta}}_i = \arg\max_{\boldsymbol{\theta}} \frac{|\mathbf{a}^{\mathsf H}(\boldsymbol{\theta})\hat{\mathbf{u}}_i|^2}{\mathbf{a}^{\mathsf H}(\boldsymbol{\theta})\hat{\mathbf{R}}_{\mathrm{off},i}^{-1}\mathbf{a}(\boldsymbol{\theta})}.
  \label{eq:doa}
\end{equation}
Since the steering vector is estimated from the data, this approach requires a higher SNR than detection with a known beam, and is hence limited to the brightest pulsars. A numerical validation is left for future work.

\subsubsection{Position and time}
The beamformed output $\mathbf{w}_i^{\mathsf H}\mathbf{y}[\ell]$ yields the pulse train of the $i$th pulsar, from which the TOA in \eqref{eq:toa} is estimated. Since \eqref{eq:toa} is defined in the inertial frame, the position and clock offset follow from the TOAs of at least four pulsars, without knowledge of their body-frame directions.

\begin{table}[t]
\caption{Example configuration of a phased array}
\label{tab:example_config}
\centering
\renewcommand{\arraystretch}{1.15}
\begin{tabular}{|p{3.6cm}|p{3.8cm}|}
\hline
\textbf{Parameter} & \textbf{Value} \\ \hline
Aperture & $2\times4$~m$^2$ (vehicle roof) \\ \hline
Center frequency, band & 1.4~GHz, 1.2--1.6~GHz \\ \hline
Elements, spacing & $N=666$, $\lambda/2\approx0.107$~m \\ \hline
Polarizations & $N_{\mathrm p}=2$ \\ \hline
$N A_{\mathrm{el}}$, $\eta$, projection & 7.6~m$^2$, 0.8, $\cos 30^\circ$ \\ \hline
$T_{\mathrm{sys}}$ (assumed) & 60~K (uncooled LNA, sky, ground) \\ \hline
SEFD, $2k_{\mathrm B}T_{\mathrm{sys}}/(\eta N A_{\mathrm{el}}\cos 30^\circ)$ & $\approx 3.1\times10^4$~Jy \\ \hline
$\Delta\nu_{\mathrm{eff}}$ (assumed) & 250~MHz after RFI excision \\ \hline
Digitization loss & $\beta=1.16$ \\ \hline
Simultaneous beams & $K\ge4$, $t_{\mathrm{obs},i}=T$ \\ \hline
\end{tabular}
\end{table}

\subsection{Dedispersion, folding and matched filtering}
\label{sec:toa}
The dispersive delay across the band can smear the pulse, i.e., $W_{\mathrm{eff},i}\gg W_i$, which reduces the last factor of \eqref{eq:snr_array}~\cite[(6.4)--(6.5)]{lorimer2005handbook}. Using the DM of the corresponding pulsar, coherent dedispersion of each beam output removes the smearing within each channel~\cite{hankins1975pulsar},~\cite[Sec.~5.3]{lorimer2005handbook}, after which the signal power is computed and aligned across the channels. The result is folded, i.e., synchronously averaged, at the predicted Doppler-shifted pulse period, which accumulates the pulse energy over $t_{\mathrm{obs},i}$ into a profile of $N_{\mathrm b}$ phase bins. The profile is modeled as~\cite[(8.1)]{lorimer2005handbook}
\begin{equation}
  p_i[k] = \mu_i + b_i\, h_i(\phi_k - \tau_i) + n_i[k], \quad k=1,\ldots,N_{\mathrm b},
  \label{eq:profile_model}
\end{equation}
where $\phi_k$ is the phase of the $k$th bin, $h_i(\cdot)$ is the zero-mean template of the pulse shape, $\mu_i$ is the baseline, $b_i$ the amplitude, $\tau_i$ the phase offset, and $n_i[k]$ is white noise with standard deviation $\sigma_n$. The matched filter correlates the profile with the template, i.e.,
\begin{equation}
  c_i(\tau) = \sum_{k=1}^{N_{\mathrm b}} p_i[k]\, h_i(\phi_k - \tau),
  \label{eq:matched_filter}
\end{equation}
which serves two purposes. For detection, the normalized peak $\Lambda_i = \max_{\tau} c_i(\tau)/(\sigma_n\|\mathbf{h}_i\|)$, where $\mathbf{h}_i$ collects the template samples, is compared to a threshold set by the probability of false alarm, and attains approximately the SNR in \eqref{eq:snr_array}. For timing, the peak location $\hat{\tau}_i=\arg\max_{\tau} c_i(\tau)$ yields the TOA, up to an integer number of periods, as $P_i\hat{\tau}_i$ relative to the fiducial point of the template. Evaluated in the frequency domain, its precision is limited by the SNR rather than the bin width~\cite{taylor1992timing}, i.e., $\sigma_{\mathrm{TOA}} \approx W_{\mathrm{eff},i}/\mathrm{SNR}_i$~\cite[(8.2)]{lorimer2005handbook}.

During acquisition, the matched filter is evaluated over the phase offset~\cite{heusdens2012match,kabakchiev2015detection} and, if the Doppler shift is uncertain, over a small grid of periods around the predicted value, for which GPU-accelerated techniques are available~\cite{white2025pulscan}. Once the navigation filter has converged, its predictions reduce the search to a narrow window. In summary, the beamformer and coherent dedispersion are matched to the spatial and dispersive responses of the signal voltage, while folding and template correlation are matched to the period and shape of its power.

\subsection{Navigation filter and clock estimation}
\label{sec:navfilter}
The navigation filter estimates the position $\mathbf{x}$, velocity $\dot{\mathbf{x}}$, attitude $\mathbf{q}$ and clock offset $\delta t_{\mathrm{clk}}$ of the platform. The position, velocity and clock offset follow from the TOAs of all pulsars, using the measurement model \eqref{eq:toa} and timing models maintained by pulsar timing arrays and observatories~\cite{becker2018pulsar}. TOA-based Kalman filters, including phase ambiguity resolution and relativistic corrections~\cite{ashby2006relativity}, have been studied extensively for X-ray pulsar navigation~\cite{Sheikh2006,xiaolin2018pulsar}, and carry over to radio TOAs once the dispersive delays are corrected. Since the clock offset is estimated jointly with the position, a snapshot solution requires at least four pulsars, as in GNSS, whereas fewer suffice when the filter is aided, e.g., by an inertial navigation system. The velocity follows from the rate of change of the TOAs, i.e., from the Doppler shift.

The estimated clock offset also disciplines the on-board oscillator, exploiting the long-term stability of pulsars. As the TOAs are referred to the SSB, so is the position $\hat{\mathbf{x}}$. For a terrestrial platform, the geocentric position is $\hat{\mathbf{x}}-\mathbf{x}_\oplus(t)$, where the position of the Earth $\mathbf{x}_\oplus(t)$ is given by the planetary ephemeris, and the Earth-fixed position follows from the Earth orientation parameters. The attitude follows from the body-frame directions $\hat{\boldsymbol{\theta}}_i$ estimated by the calibrated array and the known inertial directions of the pulsars. At least two pulsars in distinct directions are required for the full attitude, which is fused with the IMU to bound the gyroscope drift.

The navigation filter also closes the loop with the earlier stages, as shown in Fig.~\ref{fig:receiver_chain}. The pulse phase and Doppler shift predicted from $\hat{\mathbf{x}}$ and $\hat{\dot{\mathbf{x}}}$ enable both the gating and the folding without smearing, while the attitude $\hat{\mathbf{q}}$ enables steering beams towards pulsars which are too weak for gating. The useful $t_{\mathrm{obs},i}$ in \eqref{eq:snr_array} is therefore limited by the navigation filter and the on-board clock. Table~\ref{tab:snr_levers} summarizes the contribution of each subsystem to the SNR.

\begin{table}[t]
\caption{TOA precision and range error per pulsar for the configuration in Table~\ref{tab:example_config}. Pulsar parameters from the ATNF catalogue (v2.8.1)~\cite{manchester2005atnf} with $W\approx W_{50}$.}
\label{tab:example_budget}
\centering
\renewcommand{\arraystretch}{1.15}
\begin{tabular}{|l|c|c|c|c|c|}
\hline
\textbf{Pulsar} & $S_{1400}$ & $P$ & $W_{50}$ & \multicolumn{2}{c|}{$c\,\sigma_{\mathrm{TOA}}$ [km]} \\
 & [mJy] & [ms] & [ms] & 1~h & 6~h \\ \hline
J0437$-$4715 & 150 & 5.76 & 0.14 & 1.2 & 0.5 \\ \hline
B0833$-$45 (Vela) & 1050 & 89.3 & 1.7 & 1.8 & 0.8 \\ \hline
B0329$+$54 & 203 & 714.5 & 6.6 & 25 & 10 \\ \hline
B1641$-$45 & 300 & 455.1 & 8.0 & 29 & 12 \\ \hline
\end{tabular}
\end{table}

\begin{figure*}[t]
  \centering
  \includegraphics[width=0.85\textwidth]{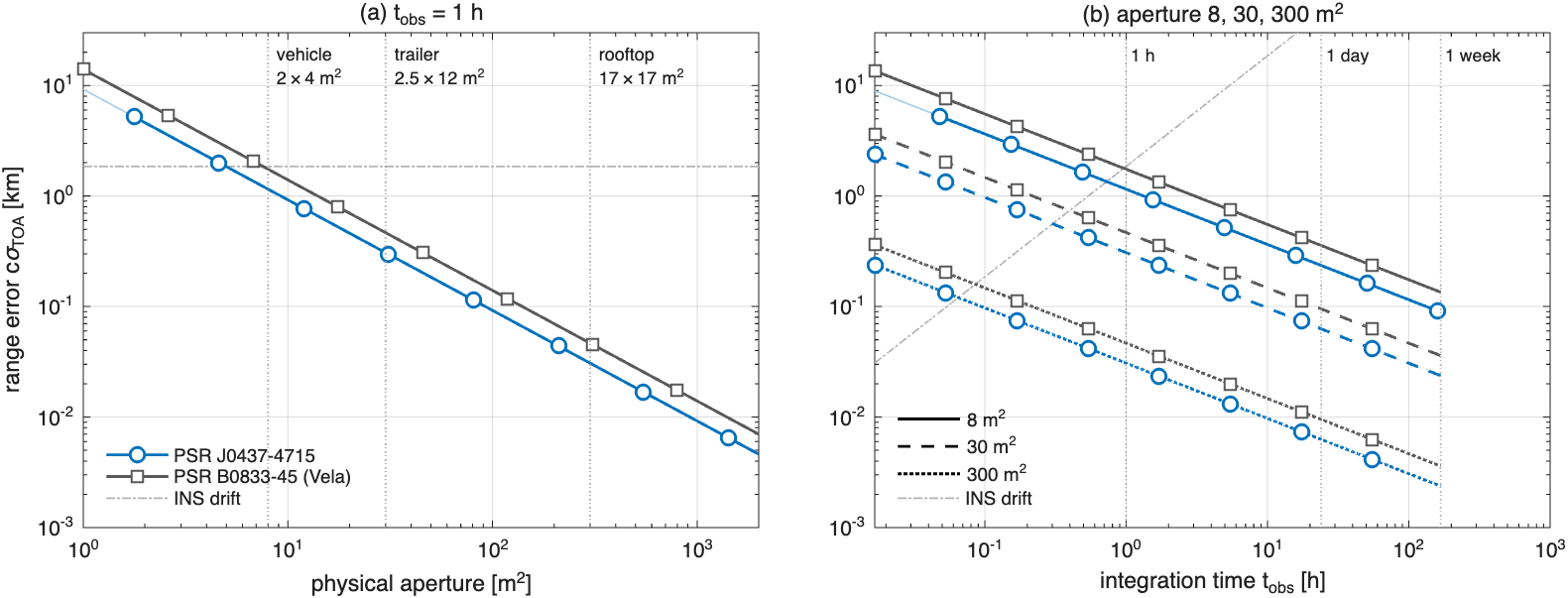}
  \caption{\textbf{Range error $c\,\sigma_{\mathrm{TOA}}$} predicted by \eqref{eq:snr_array} for the array parameters in Table~\ref{tab:example_config} and the two strongest pulsars, PSR~J0437$-$4715 and the Vela pulsar~\cite{manchester2005atnf}, (a) versus the physical aperture for $t_{\mathrm{obs}}=1$~h, and (b) versus the integration time for apertures of 8, 30 and 300~m$^2$. The gray dash-dotted line denotes the requirement, i.e., the position drift of a navigation-grade INS (approximately 1.85~km/h), which is met where a curve lies below it.}
  \label{fig:range_budget}
\end{figure*}

\section{An Example Configuration}
\label{sec:example}
To illustrate the SNR budget in \eqref{eq:snr_array}, we consider a phased array which is mounted on the roof of a van or a truck, with a physical aperture of $2\times4$~m$^2$. The design parameters and the assumptions are summarized in Table~\ref{tab:example_config}. At a center frequency of 1.4~GHz, i.e., $\lambda\approx0.21$~m, a half-wavelength spacing of the elements yields $N=18\times37=666$ dual-polarized elements. For a densely filled array, the effective area per element at broadside is approximately the cell area, i.e., $A_{\mathrm{el}}\approx(\lambda/2)^2$, and hence $N A_{\mathrm{el}}\approx7.6$~m$^2$. Including a coherence efficiency of $\eta=0.8$ and a projection loss of $\cos 30^\circ$ for a pulsar at $30^\circ$ from zenith, the effective area is $5.3$~m$^2$, which corresponds to an SEFD of approximately $3\times10^4$~Jy for $T_{\mathrm{sys}}=60$~K. We assume a usable bandwidth of $\Delta\nu_{\mathrm{eff}}=250$~MHz out of 1.2--1.6~GHz, since the GNSS and aeronautical radar bands in this range are excised, and a digitization loss of $\beta=1.16$~\cite[(A1.22)]{lorimer2005handbook}. The integration times denote the accumulated on-source time at a fixed zenith angle of $30^\circ$. Due to the rotation of the Earth, longer integrations span multiple passes, and the projection loss varies over each pass.

\subsection{Range error per pulsar}
Table~\ref{tab:example_budget} lists the resulting TOA precision, using $\sigma_{\mathrm{TOA}}\approx W_{\mathrm{eff}}/(\mathrm{SNR})$ with $W_{\mathrm{eff}}\approx W_{50}$, for a selection of the brightest pulsars at 1.4~GHz~\cite{manchester2005atnf}. Note that only the brightest pulsars are usable, namely PSR J0437$-$4715 and the Vela pulsar, which yield a range precision of approximately 1--2~km after 1~hour, and below 1~km after 6~hours of integration. Bright slow pulsars, such as PSR B0329$+$54, yield an SNR of the same order, but their wide pulses limit the precision to tens of kilometers, whereas a typical timing-array MSP, such as PSR J1713$+$0747, is not detectable within an hour. It is worth noting that this budget is optimistic in several respects. Firstly, PSR B1641$-$45 has a large DM, and scattering at 1.4~GHz broadens its pulse beyond $W_{50}$. Secondly, the Vela pulsar is a young pulsar with glitches and timing noise, which limits the long-term predictability of its timing model. Finally, the visibility of the pulsars depends on the latitude of the vehicle, e.g., PSR J0437$-$4715 and the Vela pulsar never rise above the horizon at latitudes north of approximately $45^\circ$N, whereas PSR B0329$+$54 is not visible south of approximately $36^\circ$S.

\subsection{Range error for varying aperture size and integration time}
Fig.~\ref{fig:range_budget} generalizes Table~\ref{tab:example_budget} to other aperture sizes and integration times. Since $\sigma_{\mathrm{TOA}}\propto 1/(N A_{\mathrm{el}}\sqrt{t_{\mathrm{obs}}})$ in \eqref{eq:snr_array}, the range error decreases by a factor of 10 for a 10 times larger aperture, whereas the same improvement requires a 100 times longer integration. For the 8~m$^2$ array, the range error of both pulsars falls below the typical drift of a navigation-grade INS, i.e., approximately 1~nautical mile (1.85~km) in the first hour~\cite[Ch.~4]{groves2013principles}, after approximately 1~hour of integration. For the two strongest pulsars, a trailer-mounted array of approximately 30~m$^2$ yields a range precision of approximately 0.3~km for PSR J0437$-$4715 and 0.5~km for the Vela pulsar after 1~hour, and approximately 0.1~km after 6 and 24~hours respectively. Furthermore, a precision of approximately 30--50~m within 1~hour requires an aperture of approximately 300~m$^2$, i.e., slightly larger than a tennis court, which is only feasible for fixed installations or large platforms such as ships. It is worth noting that the narrow pulse of PSR J0437$-$4715 compensates for its seven times lower flux density, such that both pulsars yield a comparable range precision. Note that the curves in Fig.~\ref{fig:range_budget} are based on radiometer noise only, and do not include pulse jitter, timing-model errors or the dynamics of the platform, which set a lower limit on the achievable range error, and that integration times of days require a precise prediction of the pulse phase by the navigation filter (see Section~\ref{sec:navfilter}). A more representative measure of the navigation performance would combine the range errors of the strongest pulsars visible at a given location into a 3D position error ellipsoid, which also captures their geometry, and is left for future work.

Consequently, a vehicle-sized array does not support a GNSS-like snapshot solution with four or more pulsars. However, range measurements of one or two bright pulsars at the kilometer level can bound the drift of an inertial navigation system along the corresponding lines of sight, provided that the on-board clock is sufficiently stable, or conversely discipline the clock when the position is known, e.g., for a stationary platform. A larger aperture, e.g., a trailer-mounted array, increases the SNR linearly with $N$ in \eqref{eq:snr_array}, and is required for a standalone solution.

\section{Conclusion}
\label{sec:conclusion}
In this paper, we revisited radio pulsar navigation as a complementary source of position, attitude and time in GNSS-denied environments. We presented a receiver architecture whose subsystems were related to the terms of the radiometer equation, and in which the navigation filter closes the loop by predicting the pulse phase and Doppler shift. Furthermore, we showed analytically that pulsar gating enables simultaneous beams towards multiple bright pulsars in the presence of strong RFI, without knowledge of the platform attitude or the array calibration, and that a calibrated array additionally yields the attitude. For a vehicle-mounted array of 8~m$^2$, the brightest pulsars yield a range error of approximately 1--2~km within one hour, which can bound the drift of an inertial navigation system along the line of sight or discipline the on-board clock, whereas a standalone solution requires larger apertures. In future work, we aim to validate the proposed architecture on real observations, and to develop estimators and derive performance bounds for the joint estimation of position and time using multiple pulsars.

\section*{Acknowledgment}
The authors thank Alle-Jan van der Veen, David Prinsloo and Rehan Akmal for insightful discussions during the preparation of this work, and Jasper Brinkgreve for his careful reading of the manuscript. The authors used Claude (Anthropic) to assist with literature research, language editing, minor revisions of the manuscript text, and editing of Figs.~1--4. All AI-assisted content was reviewed, verified, and validated by the authors, who take responsibility for the final manuscript.

\bibliographystyle{IEEEtran}
\bibliography{ref}

\end{document}